\documentclass[
    aip,
    amsmath,
    amssymb,
    reprint
]{revtex4-2}

\usepackage[utf8]{inputenc}
\usepackage[T1]{fontenc}
\usepackage{mathptmx}
\usepackage{xcolor}
\usepackage{soul}
\sethlcolor{yellow}
\usepackage[normalem]{ulem}
\usepackage{bm}
\usepackage{siunitx}
\usepackage{graphicx}
\graphicspath{{figures/}}
\usepackage{booktabs}
\usepackage{multirow}
\usepackage{tabularx}
\usepackage{placeins}

\begin{document}
\title{
Sub-200~nm Resolution Magneto-Optic Microscopy Using a Solid Immersion Lens
}

\author{Yong Jae Chang}
\thanks{These authors contributed equally to this work.}
\affiliation{
Department of Physics,
Hanyang University,
Seoul 04763,
Republic of Korea
}

\author{Yongmin Seo}
\thanks{These authors contributed equally to this work.}
\affiliation{
Department of Physics,
Hanyang University,
Seoul 04763,
Republic of Korea
}

\author{Taehyun Kim}
\thanks{These authors contributed equally to this work.}
\affiliation{
Department of Physics,
Hanyang University,
Seoul 04763,
Republic of Korea
}

\author{Sejun Yoon}
\affiliation{
Department of Physics,
Hanyang University,
Seoul 04763,
Republic of Korea
}

\author{June Hwang}
\affiliation{
Department of Physics,
Hanyang University,
Seoul 04763,
Republic of Korea
}

\author{Myeongsoo Seo}
\affiliation{
Department of Materials Science and Engineering,
Pohang University of Science and Technology (POSTECH),
Pohang 37673,
Republic of Korea
}

\author{Kang Rok Choe}
\affiliation{
Department of Physics,
Pohang University of Science and Technology (POSTECH),
Pohang 37673,
Republic of Korea
}
\affiliation{
Center for Artificial Low Dimensional Electronic Systems,
Institute for Basic Science (IBS),
Pohang 37673,
Republic of Korea
}

\author{So Young Kim}
\affiliation{
Department of Materials Science and Engineering,
Pohang University of Science and Technology (POSTECH),
Pohang 37673,
Republic of Korea
}
\affiliation{
Department of Physics,
Pohang University of Science and Technology (POSTECH),
Pohang 37673,
Republic of Korea
}

\author{Jonghwan Kim}
\affiliation{
Department of Materials Science and Engineering,
Pohang University of Science and Technology (POSTECH),
Pohang 37673,
Republic of Korea
}
\affiliation{
Center for van der Waals Quantum Solids,
Institute for Basic Science (IBS),
Pohang 37673,
Republic of Korea
}
\affiliation{
Department of Physics,
Pohang University of Science and Technology (POSTECH),
Pohang 37673,
Republic of Korea
}

\author{Jun Sung Kim}
\affiliation{
Department of Physics,
Pohang University of Science and Technology (POSTECH),
Pohang 37673,
Republic of Korea
}
\affiliation{
Center for Artificial Low Dimensional Electronic Systems,
Institute for Basic Science (IBS),
Pohang 37673,
Republic of Korea
}

\author{Jun Woo Choi}
\affiliation{
Center for Semiconductor Technology,
Korea Institute for Science and Technology (KIST),
Seoul 02792,
Republic of Korea
}
\affiliation{
KU-KIST Graduate School of Converging Science and Technology,
Korea University,
Seoul 02841,
Republic of Korea
}

\author{Changmin Lee}
\email{cmlee23@hanyang.ac.kr}
\affiliation{
Department of Physics,
Hanyang University,
Seoul 04763,
Republic of Korea
}

\begin{abstract}
Magneto-optic Kerr effect microscopy is a widely used optical technique for visualizing magnetic domains, but its spatial resolution is diffraction-limited. Here, we demonstrate solid immersion lens-assisted magneto-optic Kerr effect microscopy as a simple and effective approach to enhance the spatial resolution of far-field magneto-optic imaging. By placing a high-refractive-index hemispherical lens directly on the magnetic sample, the effective numerical aperture of the optical system is increased, reducing the diffraction-limited focal spot size. Using this configuration, we achieve a spatial resolution of approximately 180~nm, representing a twofold improvement over conventional microscopy. We demonstrate its capability by imaging magnetic domains in a [Pt/Co/MgO]$_{15}$ multilayer in both scanning microscopy and wide-field imaging modalities. Field-dependent domain evolution is consistently observed in both modalities, highlighting the robustness and versatility of the approach. We further demonstrate solid immersion lens-assisted magneto-optic imaging under cryogenic conditions, underscoring its compatibility with low-temperature environments and its potential for imaging materials that develop magnetic order only upon cooling. These results establish solid immersion lens-assisted magneto-optic microscopy as a practical tabletop platform for magnetic imaging at a resolution beyond that achievable with conventional far-field magneto-optical microscopy.
\end{abstract}

\keywords{Solid immersion lens; Magneto-optic microscopy; Magnetic domain imaging; Spatial resolution enhancement; Cryogenic imaging}

\maketitle
% \linenumbers

\section{Introduction}

Direct visualization of magnetic textures is essential for understanding the fundamental behavior of magnetic materials. High spatial resolution is essential for such imaging, since magnetic domains, domain walls, and chiral spin textures can exhibit characteristic length scales well below a few hundred nanometers, which is the typical spatial resolution of conventional microscopy. This is particularly important in modern spintronics, where nanoscale textures such as skyrmions are explored as information carriers for next-generation devices, and capturing their dynamics in real time is crucial.\cite{fert2013, nagaosa2013,fert2017} Among the available imaging approaches, magneto-optic Kerr effect (MOKE) microscopy occupies a distinctive position: it provides polarization-based magnetic contrast in a far-field optical geometry, enabling fast, non-invasive, and in situ observation on a tabletop setup.\cite{mccord2015,kimel2022}

However, the spatial resolution of conventional MOKE microscopy is restricted by the diffraction limit, which is determined by the wavelength of light and the numerical aperture (NA) of the objective lens. This limitation makes it difficult to resolve magnetic textures at length scales below the diffraction limit. High-resolution magnetic imaging techniques, such as electron microscopy,\cite{yu2010, chen2022} X-ray microscopy,\cite{fischer2001,vaz2025} and nitrogen-vacancy (NV) center-based imaging,\cite{rondin2014} can overcome this limitation, but they often require demanding sample preparation, specialized large-scale facilities, complex data reconstruction, or relatively slow acquisition processes.\cite{christensen2024} Near-field optical approaches can also provide sub-diffraction spatial resolution; however, their implementation in polarization-sensitive magneto-optic measurements remains challenging because near-field detection can introduce polarization mixing and reduced optical throughput.\cite{betzig1992a, betzig1992b, fumagalli1998}

To overcome the diffraction-limited resolution of conventional far-field optics while preserving an optical microscope-based geometry, solid immersion lenses (SILs) provide a particularly attractive approach.\cite{kino1990} A SIL is an additional high-refractive-index hemispherical lens placed between the objective lens and the sample, typically in close contact with the sample surface. The objective lens focuses light through the high-index SIL, thereby increasing the effective numerical aperture of the optical system. As a result, the diffraction-limited focal spot size is reduced without relying on near-field probes.

Based on this principle, SILs have been widely used in high-resolution optical microscopy, where improved spatial resolution and enhanced light collection are essential under practical working-distance constraints. They have been implemented in optical data storage\cite{terris}, quantum emitter spectroscopy\cite{hadden2010}, quantum gas microscopy\cite{bakr2009}, and biological fluorescence imaging\cite{wang2019}, all while maintaining a far-field imaging configuration. In magneto-optic measurements, SIL-based scanning microscopy has been demonstrated for stroboscopic imaging of magnetic recording structures\cite{stotz1997}. However, direct magnetic domain visualization using SIL-assisted MOKE microscopy has remained largely unexplored.

In this work, we demonstrate that a solid immersion lens enhances the spatial resolution of far-field magneto-optic imaging. Importantly, clear magnetic domain contrast is successfully obtained in the SIL-assisted configuration, confirming that the resolution-enhanced optical geometry remains compatible with polarization-based MOKE detection. Using this approach, we achieve a spatial resolution of $\sim$180~nm, corresponding to an approximately twofold improvement over the conventional configuration. We further show that this approach enables direct visualization of magnetic domain structures with improved spatial fidelity in both scanning and wide-field MOKE configurations. These results establish SIL-assisted MOKE microscopy as a versatile route to magnetic imaging beyond the conventional far-field limit, while preserving polarization-based contrast.

\section{Results}

\subsection{SIL-assisted optical configuration}

\FloatBarrier

The SIL-assisted MOKE microscopy setup is illustrated in Fig. 1a. It performs MOKE imaging by raster-scanning a focused laser spot across the sample using a galvanometer (galvo) mirror-based scanning system. A modulated 407 nm diode laser beam is directed onto the sample, and a pair of telescope lenses (4f system) maps the galvo mirrors onto the back focal plane of the objective lens, controlling the beam incidence angle and enabling the focused spot to be swept across the specimen\cite{lee2023,dabrowski2025}. The reflected beam is analyzed using balanced photodetection, yielding the MOKE signal with enhanced signal-to-noise ratio. To further enhance the effective spatial resolution, a SIL is directly integrated onto the sample surface.

\begin{figure*}[t]
    \centering
    \includegraphics[
        width=\textwidth
    ]{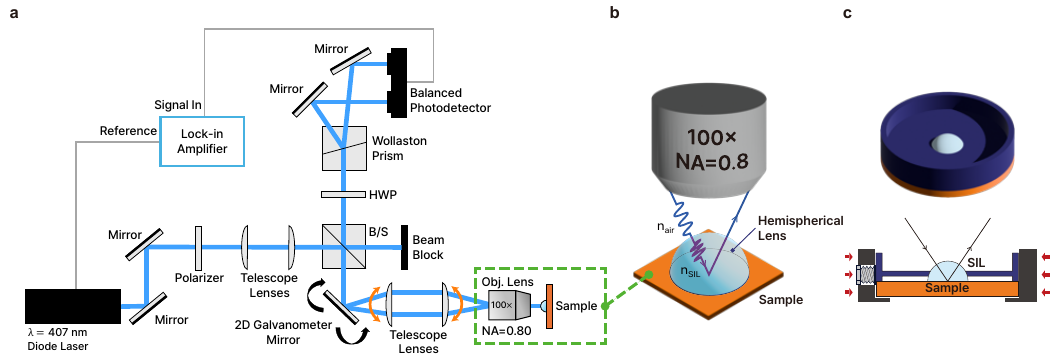}

    \caption{
    Solid immersion lens (SIL)-assisted magneto-optic microscopy setup.
    (a) Optical configuration of the SIL-assisted scanning magneto-optic Kerr effect (MOKE) microscopy system. A 407-nm diode laser is focused onto the sample through a high-numerical-aperture (NA) objective (100$\times$, NA = 0.8). The reflected polarization rotation is measured using a Wollaston prism and a balanced photodetector connected to a lock-in amplifier. Galvanometer mirrors control the laser beam's entrance angle at the objective lens, enabling the focused beam to be raster-scanned across the sample surface. HWP, half-wave plate; B/S, beam splitter.
    (b) Schematic of the focusing geometry with a hemispherical SIL. The high refractive index of the SIL reduces the wavelength of the laser, thereby improving the achievable spatial resolution.
    (c) Perspective view (top) and cross-sectional illustration (bottom) of the SIL--sample mount assembly.
    }

    \label{fig1}
\end{figure*}

The operation of a SIL relies on the introduction of a high-refractive-index medium at the sample interface, analogous to liquid immersion techniques, in which a fluid is used to enhance the effective numerical aperture; the SIL instead uses a solid dielectric in place of the liquid medium, enabling a more compact and mechanically stable optical configuration. In this work, a SIL with a hemispherical geometry is employed. Incident rays are directed toward the center of curvature, ensuring near-normal incidence at the interface and minimizing refraction. The underlying principle is similar to that of liquid immersion microscopy, where a hemispherical lens with refractive index $n$ reduces the effective imaging wavelength to $\lambda / n$, improving spatial resolution (Fig.~1b).

To estimate the expected spatial resolution, we assume that the laser beam has a Gaussian intensity profile. For Gaussian illumination of the objective entrance pupil, the full width half maximum (FWHM) diameter of the focused intensity spot is given by\cite{saleh2019}

\begin{equation}
    d_{\mathrm{FWHM}}
    =
    0.57\,M^2
    \frac{\lambda}{NA},
\end{equation}
where $M^2$ accounts for the non-ideal beam quality\cite{siegman1993} and $NA$ is the effective numerical aperture (see Supplementary Note 2 for the full derivation). 
In the SIL-assisted configuration, the hemispherical SIL increases the numerical aperture by a factor of $n_{\mathrm{SIL}}$, yielding

\begin{equation}
    d_{\mathrm{FWHM}}^{\mathrm{SIL}}
    =
    0.57\,M^2
    \frac{\lambda}{NA}\cdot\dfrac{1}{n_{SIL}}
\end{equation}

Since the same beam quality factor applies to both configurations, the relative improvement is mainly governed by the SIL-induced increase in effective numerical aperture. The S-LAH79 glass used in this study has a refractive index of $n_{\mathrm{SIL}} \approx 2.07$, leading to an expected twofold improvement in spatial resolution. Importantly, the hemispherical SIL was shown to be compatible with polarized light microscopy.\cite{stotz1997, lim2011}

A custom 3D-printed mount was designed to integrate the SIL and the sample into a single assembly, ensuring mechanical stability and flexible positioning (see Supplementary Note 4 for details). During room-temperature measurements, the SIL was placed directly onto the sample surface, while the mechanical mount was gently positioned to stabilize the SIL assembly. This unit was then fixed onto a mirror mount, providing alignment tunability within the optical setup. To minimize potential surface damage, a small spacing was intentionally maintained between the SIL mount and the specimen, as illustrated in Fig.~1c.

\subsection{Resolution enhancement}

The spatial resolution of the system was characterized to quantitatively assess the resolution enhancement achieved by the SIL configuration. Figure 2a shows a bright-field image of a 1951 USAF resolution test target (group 7), along with a magnified view of element 7-6. For direct comparison, SIL-assisted scanning microscopy was performed using a 100$\times$ objective (NA = 0.8) as shown in Figure 2b, where features with a single line width of 2.19~$\mu$m are clearly resolved.

For quantitative analysis, line profiles were extracted across a sharp edge and fitted using an error function. The spatial resolution was determined to be 360~nm for the conventional configuration and 180~nm for the SIL configuration, corresponding to an approximately twofold enhancement (Fig.~2c). This measured improvement is consistent with the resolution enhancement previously demonstrated in conventional optical microscopy using a SIL.\cite{kino1990}

To further assess the robustness of the resolution enhancement, the spatial resolution was examined as a function of the objective-sample distance along the optical axis ($z$). A gradual degradation in resolution upon defocusing confirms that the selected focal position corresponds to the optimal imaging condition of the system (Fig.~2d). Notably, even at $\pm$1.5 $\mu$m from the optimal focus position, the measured resolution remains superior to that of the conventional configuration at its optimal focus, highlighting the stability and effectiveness of the SIL-assisted resolution enhancement.

\begin{figure}[htbp]
    \centering
    \includegraphics[
        width=0.48\textwidth
    ]{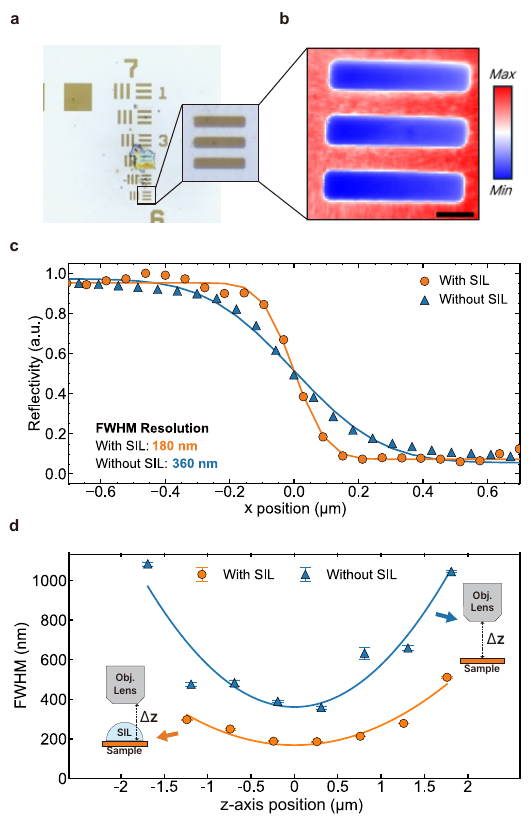}

    \caption{
    Spatial resolution enhancement and focus dependence in SIL-assisted microscopy.
    (a) Bright-field image of group 7 of the 1951 USAF resolution target. Inset: magnified image of element 7--6.
    (b) Scanning microscopy image of element 7--6 acquired using a 100$\times$ objective lens (NA = 0.8) with the solid immersion lens (SIL). The color scale represents the signal intensity. Scale bar, 3~$\mu$m.
    (c) Reflectivity line profiles measured across a sharp edge with and without the SIL. Error-function fits are used to estimate the spatial resolution, yielding full width at half maximum (FWHM) values of 180~nm with the SIL and 360~nm without the SIL.
    (d) Spatial resolution as a function of the relative objective--sample distance ($\Delta z$) along the optical axis, where $\Delta z = 0$ corresponds to the optimal focus position. Each data point represents the mean of five repeated measurements, and the error bars indicate the standard error of the mean. Inset: schematic illustrating the conventional and SIL-assisted microscopy configurations.
    }

    \label{fig2}
\end{figure}

\subsection{Enhanced Magnetic Imaging Capability}

Having established the resolution performance of the system, we next apply the SIL-assisted configuration to magneto-optic imaging of domain structures in a [Pt/Co/MgO]$_{15}$ multilayer, which exhibits strong perpendicular magnetic anisotropy\cite{johnson1996, bandiera2012} and interfacial Dzyaloshinskii–Moriya interaction.\cite{lee2016, duong2020} These properties enable the formation of chiral spin textures, including skyrmions that are stable at room temperature.\cite{boulle2016, tan2021} Moreover, the stability and characteristic periodicity ($\sim$1~$\mu$m) of the magnetic domains make it well suited for evaluating spatial resolution in this microscopy modality.

%A scanning MOKE image using a 50× objective acquired without the hemispherical lens is shown in Figure 3a, where the magnetic domains appear blurred and poorly resolved. Introducing the SIL into the conventional system (Fig.~3b) significantly improves the image contrast and spatial definition, revealing clearer domain features. This improvement is further enhanced when combined with a 100× objective (Fig.~3c), resulting in sharply resolved domain structures. The inset of Fig.~3c presents a magnified view of the domain pattern, highlighting the improved resolution compared to the corresponding inset in Fig.~3a.

A scanning MOKE image using a 50× objective acquired without the hemispherical lens is shown in Fig.~3a, where the magnetic domains appear blurred and poorly resolved. Introducing the SIL into the conventional system (Fig.~3b) significantly improves the image contrast and spatial definition, revealing clearer domain features. Notably, both images were acquired using the minimum available galvanometer voltage step. Although the scanning voltage step remains unchanged, the SIL reduces the lateral displacement at the sample plane for a given voltage increment by approximately a factor of two, effectively enabling twofold finer spatial sampling along each lateral direction without modifying the galvanometer hardware. Therefore, in addition to improving the optical spatial resolution, the SIL-assisted configuration provides finer spatial sampling at the expense of reduced field of view for a fixed galvanometer scan range. To ensure a fair comparison between the two configurations by matching their spatial sampling densities, the SIL-assisted image shown in Fig.~3b was subsampled by a factor of two along both lateral directions (see Supplementary Note 5 for details). This improvement is further enhanced when combined with a 100× objective (Fig.~3c), resulting in sharply resolved domain structures.

\begin{figure}[htbp]
    \centering
    \includegraphics[
        width=0.5\textwidth
    ]{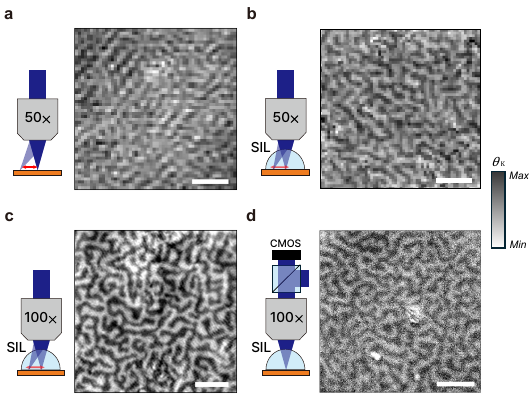}

    \caption{
    Comparison of magneto-optic microscopy images under various solid immersion lens (SIL) configurations.
    Scanning MOKE images acquired with (a) a 50$\times$ objective without the SIL,
    (b) a 50$\times$ objective with the SIL, and
    (c) a 100$\times$ objective with the SIL.
    Panel (a) exhibits a blurred image of the domain structures, whereas panel (b) reveals finer domain features enabled by the enhanced spatial resolution.
    Panel (c) further improves the resolution, providing the clearest visualization of the domain morphology.
    (d) Wide-field MOKE microscopy image acquired using a 100$\times$ objective and the SIL, with a complementary metal-oxide semiconductor (CMOS) detector.
    The grayscale ramp on the right indicates the Kerr rotation angle, $\theta_{\mathrm{K}}$. Scale bars are 3~$\mu$m.
    }

    \label{fig3}
\end{figure}

We then evaluated the spatial resolution in the magneto-optical channel by performing linescans across magnetic-domain boundaries and fitting them with Gaussian error functions (Fig.~4). The extracted spatial resolution values were approximately 390 nm without the SIL and 200 nm with the SIL, demonstrating an approximately twofold enhancement in magneto-optical spatial resolution. The slightly larger resolution values compared with those obtained from reflectivity measurements may be attributed to several factors associated with magnetic domain imaging. The extracted line profile may not be perfectly perpendicular to the local domain boundary, resulting in an apparent broadening of the measured edge width. Furthermore, the finite intrinsic width of the magnetic domain wall and possible domain-wall motion during image acquisition may also influence the measured edge profile.

\begin{figure}[htbp]
    \centering
    \includegraphics[
        width=0.5\textwidth
    ]{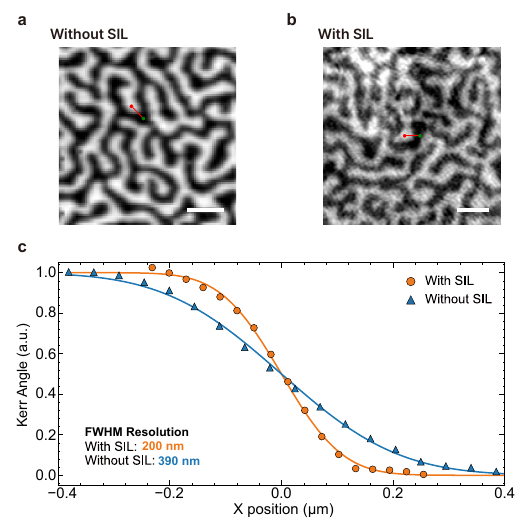}
    \caption{
    Quantitative comparison of magnetic-domain edge profiles in conventional and SIL-assisted MOKE microscopy.
    (a,b) Representative magnetic-domain images acquired (a) without and (b) with the SIL using a $100\times$ objective lens. The red lines indicate the positions at which line profiles were extracted for edge-response analysis. Scale bars are $2~\mu\mathrm{m}$.
    (c) Corresponding normalized Kerr-angle profiles and error-function fits obtained from panel (a) and (b). The extracted Gaussian FWHM values are $390~\mathrm{nm}$ without the SIL and $200~\mathrm{nm}$ with the SIL, corresponding to an approximately twofold enhancement in magneto-optical spatial resolution.
    }

    \label{figr}
\end{figure}

To evaluate whether the SIL affects the polarization-based MOKE response, we estimated the Kerr rotation angle from the calibrated balanced photodetector signal. The MOKE contrast shows a Kerr rotation amplitude of approximately $\pm 1.5$~mrad in both the conventional and SIL-assisted configurations. This result confirms that SIL integration improves the spatial resolution while preserving the magneto-optic signal.

Scanning MOKE microscopy offers high sensitivity through laser modulation and balanced photodetection, which provide a high signal-to-noise ratio for magneto-optic contrast detection. Together with the SIL-induced resolution enhancement, this approach enables sensitive spatial mapping of magneto-optic signals associated with broken time-reversal symmetry. However, since scanning MOKE microscopy relies on raster acquisition, the imaging speed is limited by the pixel-by-pixel measurement process, resulting in relatively long acquisition times.

To overcome this limitation, we further extend the SIL-assisted configuration to wide-field MOKE imaging, another common modality in magneto-optic microscopy. In this geometry, the magnetic domain pattern is acquired over a large field of view using a camera, significantly reducing the acquisition time and enabling high-speed observation of magnetic domain evolution. Although wide-field imaging generally sacrifices detection sensitivity compared with modulation-based scanning measurements, it offers a practical advantage for real-time visualization of magnetic dynamics, including current-driven domain wall motion,\cite{moore2008,miron2011,emori2013} electric-field-induced switching,\cite{maruyama2009,wang2012,matsukura2015,fert2024} racetrack memory operation,\cite{parkin2008,parkin2015} and the evolution of chiral spin textures such as skyrmions.\cite{fert2013, nagaosa2013,fert2017}

In this wide-field MOKE setup, a 405~nm diode lamp illuminates an extended area of the sample (Fig.~5c), in contrast to the focused laser spot used in the scanning configuration. The incident light is linearly polarized before reaching the sample. As in the scanning configuration, a SIL is placed directly on the specimen to enhance the effective numerical aperture. The analyzer is rotated by 10$^\circ$ from the cross-polarization condition relative to the input polarizer to optimize the magnetic contrast. As shown in Fig.~3d, wide-field MOKE imaging with the SIL, acquired using a complementary metal-oxide semiconductor (CMOS) camera, clearly resolves the domain pattern, indicating consistent performance across both scanning and wide-field configurations.

\subsection{Field-Dependent Magnetic Domain Evolution}
\begin{figure*}[t]
    \centering
    \includegraphics[
        width=\textwidth
    ]{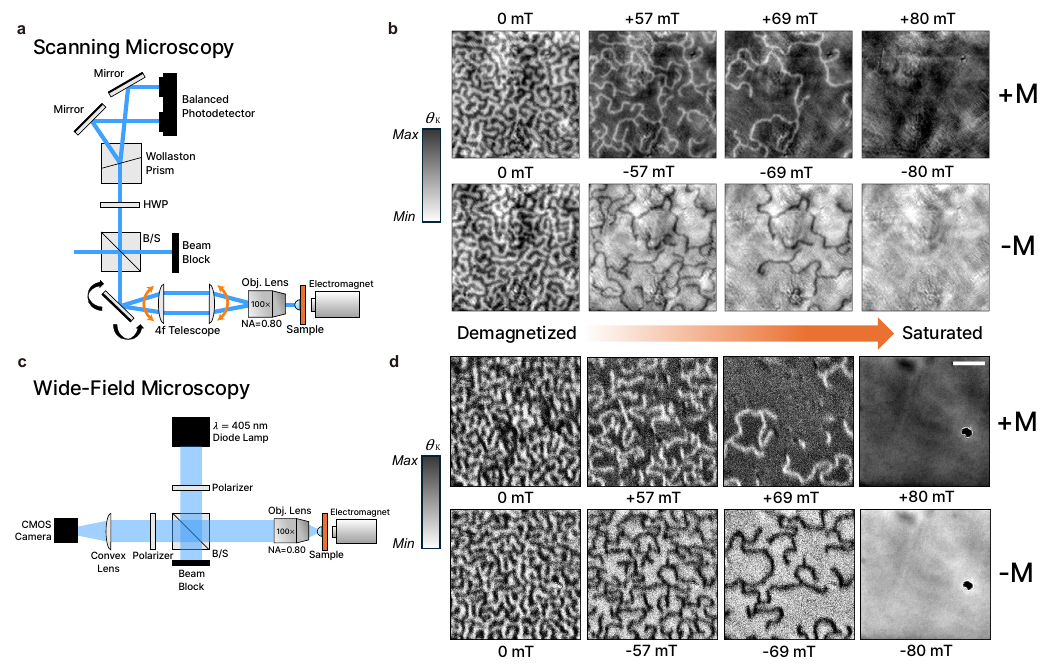}

    \caption{
    Magnetic domain evolution during a magnetic-field sweep in scanning and wide-field magneto-optic Kerr effect (MOKE) microscopy with a solid immersion lens (SIL).
    (a) Schematic of the SIL-assisted scanning MOKE microscopy setup employing balanced photodetection.
    (b) Scanning MOKE images acquired during a magnetic-field sweep from the demagnetized state to saturation. The top and bottom rows correspond to positive ($+M$) and negative ($-M$) magnetization directions, respectively. As the magnetic-field magnitude increases, the multidomain structure progressively evolves toward a single-domain saturated state.
    (c) Schematic of the SIL-assisted wide-field MOKE microscopy setup under an external magnetic field.
    (d) Wide-field MOKE images acquired under the corresponding magnetic-field sweep conditions, showing domain evolution consistent with that observed in panel (b). Scale bar, 3~$\mu$m.
    }

    \label{fig4}
\end{figure*}
% \FloatBarrier
Having confirmed the resolution enhancement in both scanning and wide-field configurations, we next assess the practical applicability of the SIL-assisted system for magnetic domain imaging. Magnetic domain evolution was imaged under an out-of-plane magnetic field using both scanning and wide-field SIL-assisted microscopy configurations, as shown in Fig.~5. As the field increases, the domains gradually narrow and the sample eventually reaches a saturated state at approximately 80~mT, reflecting a preference for a uniformly magnetized state.

Consistent domain evolution behavior is also evident in the wide-field imaging mode. Specifically, the domains progressively narrow and approach saturation, exhibiting the same trend as observed in the scanning configuration. This agreement confirms that the SIL-assisted approach reliably captures consistent domain evolution across different magneto-optic imaging modalities.

\subsection{Magnetic Imaging under Cryogenic Conditions}

The applicability of SIL-assisted MOKE microscopy was further evaluated under cryogenic conditions. Such measurements are essential for materials that develop magnetic order only below a low critical temperature or undergo temperature-driven magnetic phase transitions. SIL integration provides a practical means of improving spatial resolution in such measurements despite the restricted optical access commonly encountered in cryogenic environments, enabling detailed visualization of domain structures at low temperatures and their field-driven evolution. This restriction typically arises from vacuum windows, thermal shielding, and sample-positioning hardware, which constrain the working distance of the objective lens and limit the maximum numerical aperture that can be employed. 

In the present MOKE configuration, the 50$\times$ objective lens (NA = 0.5, 10.6~mm working distance) provides sufficient clearance to accommodate the SIL above the sample. This relatively long working distance, combined with the enhanced effective numerical aperture provided by the SIL, makes this configuration particularly suitable for cryogenic and vacuum magneto-optic measurements. Leveraging this geometric advantage, we successfully performed SIL-assisted wide-field MOKE imaging at cryogenic temperatures, demonstrating the compatibility of the platform with measurement environments having restricted optical access.

\begin{figure*}[t]
    \centering
    \includegraphics[
        width=\textwidth
    ]{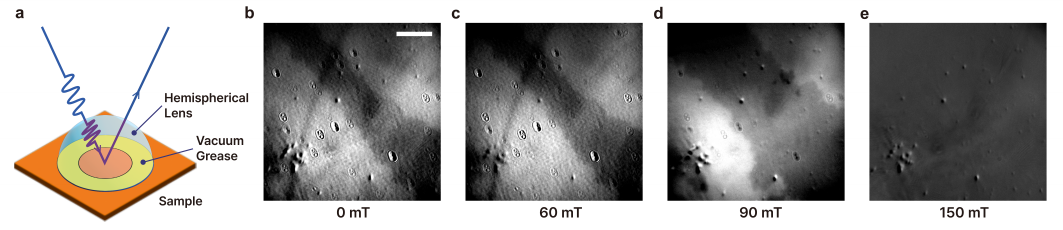}
    \caption{
    SIL-assisted wide-field MOKE imaging under cryogenic conditions.
    (a) Schematic of the hemispherical solid immersion lens (SIL) positioned on the [Pt/Co/MgO]$_{15}$ sample, with vacuum grease applied near the edge of the SIL.
    (b--e) Wide-field MOKE images acquired at applied magnetic fields of 0, 60, 90, and 150~mT, respectively, at $T = 210~\text{K}$ using 405~nm LED illumination and a 50$\times$ objective lens. With increasing magnetic field, the dark-contrast domains progressively expand and eventually evolve into a single-domain state. Scale bar, 10~$\mu$m.
    }
    \label{fig5}
\end{figure*}
% \FloatBarrier

Wide-field MOKE imaging was performed at $T = 210~\text{K}$ using a 405-nm LED illumination source and a 50$\times$ objective lens positioned outside the cryostat. A hemispherical SIL was positioned on a [Pt/Co/MgO]$_{15}$ sample, and a thin layer of vacuum grease was applied near the edge of the SIL to maintain stable mechanical contact and minimize the air gap between the SIL and the sample (Fig.~6a). Figures~6b--e show magnetic domain images acquired under applied magnetic fields of 0, 60, 90, and 150~mT, respectively. With increasing magnetic field, the dark-contrast domains progressively expanded at the expense of the bright-contrast domains, eventually reaching a single-domain state at saturation. The characteristic domain widths were also larger than those measured at room temperature, indicating a temperature-dependent modification of the magnetic domain structure. These results demonstrate the feasibility of SIL-assisted MOKE imaging under cryogenic conditions and highlight its potential for high-resolution magnetic imaging in measurement systems with restricted objective access and working-distance requirements.

\section{Discussion}
The SIL-assisted MOKE microscope developed in this work provides a practical route for enhancing the spatial resolution of far-field magneto-optic imaging within a relatively simple optical configuration. In particular, the use of 2D galvanometer-based scanning\cite{lee2023,dabrowski2025} enables rapid beam steering without requiring mechanical translation of the SIL--sample assembly. This reduces the acquisition time compared with stage-scanning approaches\cite{kasiraj1986,lee2022}, while maintaining the resolution enhancement provided by the SIL.

The measured spatial resolution follows the expected trend of an approximately twofold improvement upon introducing the SIL. Using the manufacturer-specified beam quality factor of $M^2 < 1.2$, we estimated the theoretical resolution. For the conventional configuration, the measured FWHM resolution is $359\pm6$~nm across repeated measurements, compared with a theoretical value of approximately 346~nm, corresponding to a deviation of approximately 4\%. In the SIL-assisted configuration, the measured resolution of $185\pm1$~nm differs from the theoretical value of approximately 167~nm by approximately 11\%. The comparable degree of deviation in both configurations indicates that the measured values are reasonably consistent with the theoretical expectation, with the remaining discrepancy attributable to realistic experimental factors such as slight optical misalignment, residual spherical aberration, and imperfect SIL--sample contact.

A key strength of this approach is its compatibility with scanning, wide-field, and cryogenic MOKE microscopy, since the SIL can be placed directly on the sample without major modification of the optical geometry. The galvanometer-based scanning configuration enables beam steering without translating the SIL–sample assembly and combines balanced photodetection with lock-in detection to achieve high Kerr-rotation sensitivity ($\sim 10^{-6}$~rad). The laser-based scanning geometry also offers a potential route toward time-resolved MOKE microscopy by incorporating pulsed-laser pump–probe excitation through the same hemispherical lens, enabling high-spatial-resolution investigations of ultrafast magnetization dynamics.\cite{beaurepaire1996,kimel2005,stanciu2007,kirilyuk2010,satoh2012} In contrast, the wide-field configuration enables rapid acquisition of magnetic-domain images by simultaneously detecting the entire field of view using a simple LED illumination source, making it particularly suitable for observing collective domain evolution and magnetic dynamics. This flexibility extends to cryogenic conditions, demonstrated here using a long-working-distance objective that retains the SIL's resolution enhancement despite restricted optical access, enabling the investigation of materials exhibiting magnetic ordering or phase transitions at low temperatures.

Further resolution gains beyond the hemispherical design used here may be possible with advanced SIL geometries, such as super-hemispherical or Weierstrass SILs.\cite{terris} These truncated geometries modify internal ray propagation to approach a spatial resolution scaling of $1/n^2$. Microsphere-assisted imaging offers a related strategy, using micrometer-scale dielectric spheres that enhance spatial resolution beneath each sphere\cite{wang2011}. Although a microsphere-based MOKE imaging concept has been disclosed in a patent\cite{tevelthuis2022}, peer-reviewed experimental demonstrations remain limited. Further work is needed to establish its compatibility with polarization-based magneto-optic imaging.\cite{wang2011,darafsheh2022}

\section{Methods}

\subsection{Sample growth}

The [Pt (5 nm)/Co (0.9 nm)/MgO (1.5 nm)]$_{15}$ film was grown on a thermally oxidized Si substrate by DC magnetron sputtering at room temperature in a vacuum chamber with a base pressure of $\sim 2 \times 10^{-8}$ Torr. Ta seed and capping layers ($t_{\text{seed}} = 3~\text{nm}, t_{\text{capping}} = 2~\text{nm}$) were deposited for better adhesion to the thermally oxidized Si substrate and protection from atmospheric conditions, respectively.

\subsection{Solid immersion lens}

A hemispherical SIL made of S-LAH79 glass (radius: 2~mm; \#90-859, Edmund Optics, Inc.) was used. The SIL had a refractive index of approximately $n = 2.07$ at 405--407~nm. The SIL and sample were mounted in a custom 3D-printed holder to maintain mechanical stability and allow alignment within the optical path.

\subsection{Scanning MOKE microscopy}

Scanning magneto-optic Kerr effect (MOKE) microscopy was performed using a 407~nm laser diode (iBeam smart, TOPTICA Photonics SE), internally modulated at 10~kHz and directed into a galvo mirror-based scanning system. A pair of telescope lenses formed a 4f optical system that mapped the galvo mirrors onto the back focal plane of the objective lens. Objective lenses (LMPLFLN, Olympus Corporation) with magnifications of 50$\times$ and 100$\times$ were used. The corresponding numerical apertures were NA = 0.5 and NA = 0.8, with working distances of 10.6~mm and 3.4~mm, respectively.

The reflected beam was analyzed using a half-wave plate, Wollaston prism, and a balanced photodetector (PDB250A, Thorlabs, Inc.). The half-wave plate was adjusted to equalize the intensities of the two polarization components separated by the Wollaston prism. The balanced photodetector output was demodulated using a lock-in amplifier (MFLI500, Zurich Instruments AG) referenced to the laser modulation frequency. A background gradient in the acquired MOKE images was corrected during numerical post-processing by subtracting a Gaussian-filtered background from the raw data.

\subsection{Wide-field MOKE microscopy}

Wide-field MOKE imaging was performed using a 405~nm diode lamp (M405L4, Thorlabs, Inc.) as the illumination source. The incident light was linearly polarized before reaching the sample, and the reflected light passed through an analyzer rotated by 10$^\circ$ relative to the cross-polarization condition of the input polarizer. The SIL was placed directly on the sample surface. Images were acquired using a CMOS camera (MV-CA004-10GM, Hikvision Co., Ltd) with an exposure time of approximately 2.6~ms and an acquisition frame rate of 190~Hz, averaging 4000 consecutive frames to improve the signal-to-noise ratio. The final magnetic-domain images were obtained by subtracting an averaged image acquired in the magnetically saturated state, which was used as the background reference.

\subsection{Cryogenic wide-field MOKE microscopy}

The cryogenic wide-field MOKE imaging measurements were performed using a cryogenic magnet with optical access (OptiCool, Quantum Design Inc.) at temperatures of 210 K and 300 K, following the same optical configuration as the room-temperature wide-field measurements. The SIL was placed directly on the sample surface, and a thin layer of vacuum grease was applied around the edge of the SIL to maintain stable mechanical contact with the sample. Images were acquired using a CMOS camera (Blackfly S BFS-U3-28S5M-C, Teledyne FLIR) at a frame rate of approximately 12~Hz, with exposure times of 45~ms and 63~ms for the conventional (without SIL) and SIL-assisted configurations, respectively. For each magnetic-field condition, 300--500 consecutive frames were acquired and averaged to improve the signal-to-noise ratio. The final magnetic-domain images were obtained by subtracting an averaged image acquired in the magnetically saturated state, which was used as the background reference.

\section{Conclusion}

In conclusion, the integration of a solid immersion lens (SIL) enables an approximately twofold enhancement in spatial resolution compared to conventional microscopy. The developed MOKE microscopy setup achieves sub-200~nm spatial resolution by implementing SIL-assisted scanning and wide-field imaging configurations, representing a significant advancement for far-field magneto-optic microscopy. Such high-resolution capability is essential for capturing the diverse characteristics of magnetic domains and spin textures across various materials. This approach provides  a promising platform for future investigations of nanoscale magnetic features, including domain walls and chiral spin textures such as skyrmions, with improved spatial resolution.

Existing high-resolution magnetic imaging techniques primarily rely on synchrotron- or electron-based platforms, which often require specialized facilities or restrictive sample conditions. In this context, SIL-assisted MOKE microscopy provides a complementary tabletop platform that improves the spatial resolution of optical magneto-optic imaging while retaining experimental accessibility and compatibility with real-time measurements. Taken together, these results demonstrate that SIL-assisted MOKE microscopy is a promising and practical approach toward accessible, high-resolution magnetic-domain imaging, with potential applications to the investigation of nanoscale magnetic textures.

% ============================================================
% Supplementary Material
% ============================================================
\section*{SUPPLEMENTARY MATERIAL}

Jones-matrix treatment of balanced magneto-optic Kerr effect detection;
derivation of the Gaussian-apodized pupil correction to the FWHM spot size;
characterization of the solid immersion lens-induced magnification;
design and assembly details of the custom 3D-printed SIL--sample mount;
subsampling analysis of SIL-assisted scanning MOKE images;
spatial-resolution characterization of wide-field microscopy;
evaluation of spatial uniformity in SIL-assisted scanning MOKE microscopy;
quantitative analysis of magnetic-domain edge responses at cryogenic temperature;
and comparison of cryogenic wide-field MOKE imaging with and without the SIL at 210~K;
angle-dependent magneto-optic scattering and air-gap dependence (PDF).

% ============================================================
% Acknowledgments
% ============================================================
\begin{acknowledgments}
This work was supported by the National Research Foundation of Korea (NRF) grants funded by the Korean government (MSIT) (RS-2023-00212540, RS-2024-00416036), the POSCO Science Fellowship of POSCO TJ Park Foundation, the research fund of Hanyang University (HY-202300000001173), and the KIST institutional program (26E0031).
\end{acknowledgments}

% ============================================================
% Author declarations
% ============================================================
\section*{AUTHOR DECLARATIONS}

\subsection*{Conflict of Interest}
The authors declare no competing financial interest.

\subsection*{Author Contributions}
Y.J.C. and C.L. conceived the project and wrote the manuscript. Y.J.C. led the experiments and data analysis, with contributions from Y.S., T.K., and S.Y.  under the supervision of C.L. Y.J.C., Y.S., J.H., M.S., K.R.C., and S.Y.K. carried out the cryogenic measurements under the supervision of J.K., J.S.K., and C.L. J.W.C. prepared the sample. All authors discussed the results and reviewed the manuscript.

% ============================================================
% Data availability
% ============================================================
\section*{DATA AVAILABILITY}
The data that support the findings of this study are available from the corresponding author upon reasonable request.

% ============================================================
% References
% ============================================================

\bibliography{references_APL}
\end{document}

\title{Supplementary Material for\\[0.4em]
Sub-200~nm Resolution Magneto-Optic Microscopy Using a Solid Immersion Lens}

\author{Yong Jae Chang}
\thanks{These authors contributed equally to this work.}
\affiliation{
Department of Physics,
Hanyang University,
Seoul 04763,
Republic of Korea
}

\author{Yongmin Seo}
\thanks{These authors contributed equally to this work.}
\affiliation{
Department of Physics,
Hanyang University,
Seoul 04763,
Republic of Korea
}

\author{Taehyun Kim}
\thanks{These authors contributed equally to this work.}
\affiliation{
Department of Physics,
Hanyang University,
Seoul 04763,
Republic of Korea
}

\author{Sejun Yoon}
\affiliation{
Department of Physics,
Hanyang University,
Seoul 04763,
Republic of Korea
}

\author{June Hwang}
\affiliation{
Department of Physics,
Hanyang University,
Seoul 04763,
Republic of Korea
}

\author{Myeongsoo Seo}
\affiliation{
Department of Materials Science and Engineering,
Pohang University of Science and Technology (POSTECH),
Pohang 37673,
Republic of Korea
}

\author{Kang Rok Choe}
\affiliation{
Department of Physics,
Pohang University of Science and Technology (POSTECH),
Pohang 37673,
Republic of Korea
}
\affiliation{
Center for Artificial Low Dimensional Electronic Systems,
Institute for Basic Science (IBS),
Pohang 37673,
Republic of Korea
}

\author{So Young Kim}
\affiliation{
Department of Materials Science and Engineering,
Pohang University of Science and Technology (POSTECH),
Pohang 37673,
Republic of Korea
}
\affiliation{
Department of Physics,
Pohang University of Science and Technology (POSTECH),
Pohang 37673,
Republic of Korea
}

\author{Jonghwan Kim}
\affiliation{
Department of Materials Science and Engineering,
Pohang University of Science and Technology (POSTECH),
Pohang 37673,
Republic of Korea
}
\affiliation{
Center for van der Waals Quantum Solids,
Institute for Basic Science (IBS),
Pohang 37673,
Republic of Korea
}
\affiliation{
Department of Physics,
Pohang University of Science and Technology (POSTECH),
Pohang 37673,
Republic of Korea
}

\author{Jun Sung Kim}
\affiliation{
Department of Physics,
Pohang University of Science and Technology (POSTECH),
Pohang 37673,
Republic of Korea
}
\affiliation{
Center for Artificial Low Dimensional Electronic Systems,
Institute for Basic Science (IBS),
Pohang 37673,
Republic of Korea
}

\author{Jun Woo Choi}
\affiliation{
Center for Semiconductor Technology,
Korea Institute for Science and Technology (KIST),
Seoul 02792,
Republic of Korea
}
\affiliation{
KU-KIST Graduate School of Converging Science and Technology,
Korea University,
Seoul 02841,
Republic of Korea
}

\author{Changmin Lee}
\email{cmlee23@hanyang.ac.kr}
\affiliation{
Department of Physics,
Hanyang University,
Seoul 04763,
Republic of Korea
}

\maketitle

% ============================================================
% Supporting Information contents
% ============================================================

% \noindent
% \textbf{This Supporting Information file includes:}

% \begin{itemize}
%     \item Supporting Notes 1--4
%     \item Figures S1--S2
% \end{itemize}

% \newpage

% ============================================================
% Supplementary Note 1
% ============================================================

\section*{Supplementary Note 1: Matrix treatment of the microscope configuration}

The polarization response of the balanced MOKE microscope can be described
using Jones calculus. The electric field at the output of the half-wave plate
(HWP) is written as

\begin{equation}
\begin{bmatrix}
E_x^{M} \\
E_y^{M}
\end{bmatrix}
=
J_{\mathrm{HWP}}
\!\left[
\frac{1}{2}
\left(
\theta+\frac{\pi}{4}
\right)
\right]
\cdot
J_{\mathrm{MOKE}}
\cdot
J_{\mathrm{LP}}(\theta)
\cdot
\begin{bmatrix}
E_x \\
E_y
\end{bmatrix}.
\label{eq:jones_general}
\end{equation}

After the linear polarizer (LP), the incident field can be written as

\begin{equation}
J_{\mathrm{LP}}(\theta)
\begin{bmatrix}
E_x \\
E_y
\end{bmatrix}
=
E_0
\begin{bmatrix}
\cos\theta \\
\sin\theta
\end{bmatrix}.
\label{eq:lp_output}
\end{equation}

For the magneto-optic reflection, we use the Jones matrix

\begin{equation}
J_{\mathrm{MOKE}}
=
\begin{bmatrix}
r & \gamma \\
-\gamma & r
\end{bmatrix},
\label{eq:moke_matrix}
\end{equation}

where $r$ is the complex co-polarized reflection coefficient and $\gamma$
is the off-diagonal magneto-optic coefficient. The Jones matrix of a
HWP whose fast axis is oriented at an angle $\phi$ is

\begin{equation}
J_{\mathrm{HWP}}(\phi)
=
\begin{bmatrix}
\cos 2\phi & \sin 2\phi \\
\sin 2\phi & -\cos 2\phi
\end{bmatrix}.
\label{eq:hwp_matrix}
\end{equation}

Setting
$\phi=\tfrac{1}{2}(\theta+\tfrac{\pi}{4})$
and substituting Eqs.~\eqref{eq:lp_output}--\eqref{eq:hwp_matrix}
into Eq.~\eqref{eq:jones_general} gives

\begin{equation}
\begin{bmatrix}
E_x^{M} \\
E_y^{M}
\end{bmatrix}
=
\frac{E_0}{\sqrt{2}}
\begin{bmatrix}
r-\gamma \\
r+\gamma
\end{bmatrix}.
\label{eq:output_field}
\end{equation}

The Wollaston prism separates the two orthogonal polarization components.
Their detected intensities are therefore

\begin{align}
I_x &= \frac{I_0}{2}|r-\gamma|^2, \\
I_y &= \frac{I_0}{2}|r+\gamma|^2,
\end{align}

where $I_0\propto|E_0|^2$.

Defining the balanced signal as
$\Delta I=I_y-I_x$ yields

\begin{align}
\Delta I
&=
\frac{I_0}{2}
\left(
|r+\gamma|^2-|r-\gamma|^2
\right) \nonumber
\\
&=
I_0
\left(
r\gamma^{*}+r^{*}\gamma
\right) \nonumber
\\
&=
2I_0|r|^2
\operatorname{Re}
\!\left(
\frac{\gamma}{r}
\right).
\label{eq:delta_I}
\end{align}

The total detected intensity is

\begin{equation}
I_x+I_y
=
I_0
\left(
|r|^2+|\gamma|^2
\right).
\end{equation}

With the present sign convention, the complex Kerr angle is defined as

\begin{equation}
\Phi_{\mathrm{K}}
=
\theta_{\mathrm{K}}+i\epsilon_{\mathrm{K}}
\simeq
\frac{\gamma}{r},
\end{equation}

where $\theta_{\mathrm{K}}$ and $\epsilon_{\mathrm{K}}$ are the Kerr rotation and Kerr
ellipticity, respectively. For $|\gamma/r|\ll1$, the normalized balanced
signal becomes

\begin{equation}
\frac{\Delta I}{I_x+I_y}
=
\frac{
2\operatorname{Re}(\gamma/r)
}{
1+|\gamma/r|^2
}
\simeq
2\theta_{\mathrm{K}}.
\label{eq:normalized_moke}
\end{equation}

Thus, the balanced MOKE signal is directly proportional to the Kerr rotation
in the small-angle limit. Reversing the detector subtraction order reverses
only the sign of the measured signal.

\newpage

% ============================================================
% Supplementary Note 2
% ============================================================

\section*{Supplementary Note 2: Gaussian-apodized pupil correction to the FWHM spot size}

For a uniformly illuminated circular pupil, the normalized focal-plane
intensity distribution is described by the Airy pattern,

\begin{equation}
\frac{I(u)}{I(0)}
=
\left[
\frac{2J_1(u)}{u}
\right]^2,
\qquad
u
=
\frac{2\pi\,\mathrm{NA}}{\lambda}\rho_f,
\label{eq:airy}
\end{equation}

where $J_1$ is the first-order Bessel function, $\lambda$ is the wavelength of the incident light, NA is the numerical aperture of the focusing objective, and $\rho_f$ is the radial coordinate in the focal plane. The half-maximum condition is satisfied at
$u_{1/2}\simeq1.62$, giving

\begin{equation}
\mathrm{FWHM}_{\mathrm{Airy}}
=
2\rho_{f,1/2}
=
\frac{u_{1/2}}{\pi}
\frac{\lambda}{\mathrm{NA}}
\simeq
0.51
\frac{\lambda}{\mathrm{NA}}.
\label{eq:airy_fwhm}
\end{equation}

In the present microscope, the incident laser beam is assumed to have a
Gaussian intensity profile and to approximately fill the entrance aperture
of the objective in terms of its $1/e^2$ intensity diameter,

\begin{equation}
D_{1/e^2,\mathrm{beam}}
\simeq
D_{\mathrm{aperture}}.
\end{equation}

Equivalently, the Gaussian $1/e^2$ intensity radius $W$ is approximately
equal to the entrance-pupil radius $a$, or $W \simeq a$.

The normalized intensity at the pupil edge is then

\begin{equation}
\frac{I(a)}{I(0)}
=
\exp
\!\left[
-2
\left(
\frac{a}{W}
\right)^2
\right]
\simeq
\exp(-2)
\simeq
0.14.
\label{eq:edge_intensity}
\end{equation}

Using the normalized pupil coordinate $s=\rho/a$, the corresponding
Gaussian pupil-field amplitude can be written as

\begin{equation}
P(s)
=
\exp(-s^2),
\qquad
0\leq s\leq1.
\label{eq:gaussian_pupil}
\end{equation}

Within the scalar diffraction approximation, the focal-plane field is
proportional to the zeroth-order Hankel transform of the pupil field,

\begin{equation}
E(u)
\propto
\int_0^1
\exp(-s^2)
J_0(us)
s\,ds,
\label{eq:hankel}
\end{equation}

and the normalized intensity is

\begin{equation}
\frac{I(u)}{I(0)}
=
\frac{|E(u)|^2}{|E(0)|^2}.
\label{eq:gaussian_intensity}
\end{equation}

Numerical evaluation of Eq.~\eqref{eq:hankel} gives the half-maximum
position at $u_{1/2}\simeq1.78$. The corresponding full width at half
maximum is therefore

\begin{equation}
\mathrm{FWHM}_{\mathrm{Gaussian}}
=
\frac{u_{1/2}}{\pi}
\frac{\lambda}{\mathrm{NA}}
\simeq
0.57
\frac{\lambda}{\mathrm{NA}}.
\label{eq:gaussian_fwhm}
\end{equation}

This value is slightly larger than the Airy-pattern FWHM because Gaussian apodization reduces the illumination near the pupil edge relative to a uniformly illuminated aperture.

Finally, to account for non-ideality, the beam-quality factor $M^2$ is incorporated, yielding the estimated FWHM spot size:

\begin{equation}
\boxed{
\mathrm{FWHM}
\simeq
0.57\,M^2
\frac{\lambda}{\mathrm{NA}}
}.
\label{eq:final_fwhm}
\end{equation}

\newpage
% ============================================================
% Supplementary Note 3
% ============================================================

\section*{Supplementary Note 3: Magnification effect of the SIL}

\begin{figure}[htbp]
    \centering
    \includegraphics[
        width=\textwidth
    ]{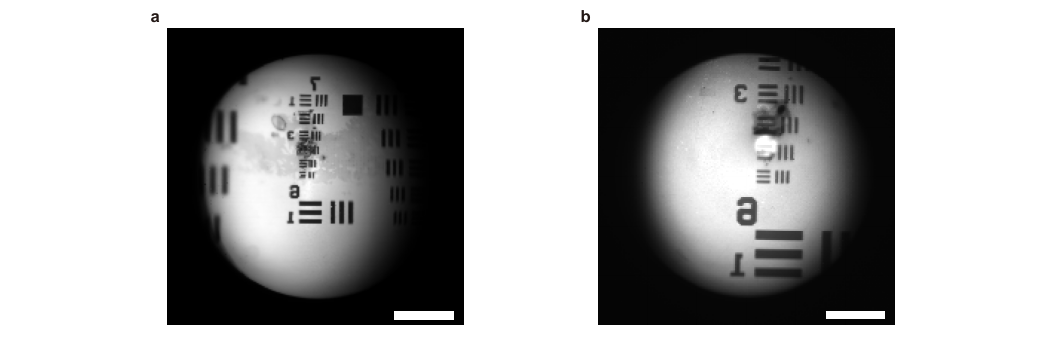}

    \caption{
    Magnification effect of the solid immersion lens (SIL).
    Images of a resolution target acquired by scanning microscopy using a 100$\times$ objective (a) without the SIL and (b) with the SIL.
    The increase in lateral magnification is consistent with the expected magnification factor of a hemispherical SIL, approximately given by its refractive index, $n_{\mathrm{SIL}}\simeq2$.
    Scale bars are 100~$\mu\mathrm{m}$ in panel (a) and
    50~$\mu\mathrm{m}$ in panel (b).
    }
    \par\smallskip
    {\raggedright\footnotesize\textbf{Alt text:} Side-by-side scanning microscopy images of a resolution target show increased lateral magnification when a solid immersion lens (SIL) is used. The same target features appear approximately twice as large with the SIL compared with the conventional configuration.\par}

    \label{fig:sup1}
\end{figure}

The image magnification arises from the reduced wavelength ($\lambda/n_{\mathrm{SIL}}$) inside the high-index SIL, as discussed in the main text. For an ideal hemispherical lens with the sample positioned at the center of curvature, the effective numerical aperture and lateral magnification are both increased by approximately the refractive index of the SIL:

\begin{equation}
\mathrm{NA}_{\mathrm{eff}}
\simeq
n_{\mathrm{SIL}}\,\mathrm{NA},
\qquad
M_{\mathrm{eff}}
\simeq
n_{\mathrm{SIL}}\,M_0,
\label{eq:sil_na_mag}
\end{equation}

where $M_0$ is the magnification of the microscope without the SIL.
Thus, for $n_{\mathrm{SIL}}\simeq2$, an approximately twofold increase in
lateral magnification is expected. This effect is directly observed in
Fig.~\ref{fig:sup1}, where the same resolution target appears approximately
twice as large after introducing the SIL.

% ============================================================
% Supplementary Note 4
% ============================================================
\newpage
\section*{Supplementary Note 4: 3D-printed SIL--sample mount}

\begin{figure}[htbp]
    \centering
    \includegraphics[
        width=\textwidth
    ]{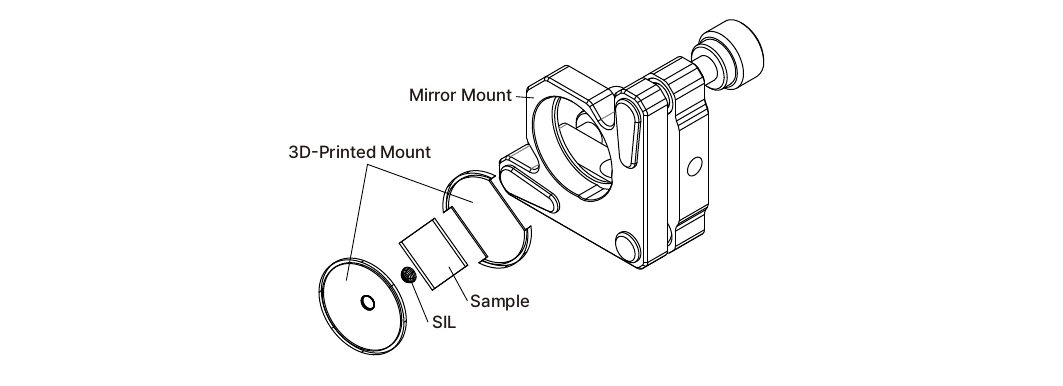}

    \caption{
    3D-printed SIL--sample mount.
    Schematic of the custom mount used to position and mechanically
    stabilize the SIL on the sample.
    }
    \par\smallskip
    {\raggedright\footnotesize\textbf{Alt text:} A schematic of a custom 3D-printed mount illustrates how a hemispherical solid immersion lens (SIL) is positioned directly on a sample and stabilized by an upper retaining structure. The assembly is secured inside a mirror mount.\par}

    \label{fig:sup2}
\end{figure}

A custom 3D-printed mount was designed to securely position the SIL on the sample. The mount was sized to fit within a mirror
mount (KM100, Thorlabs, Inc.). The sample was secured to the base of the mount using double-sided tape, while the SIL was placed directly on the sample without adhesive at the SIL--sample interface. The upper part of the 3D-printed mount was then positioned over the SIL to constrain its lateral motion and maintain stable contact with the sample. Finally, the set screw on the mirror mount was tightened to secure the assembly in place.

% ============================================================
% Supplementary Note 5
% ============================================================
\newpage
\section*{Supplementary Note 5: Subsampling analysis of SIL-assisted MOKE images}
\begin{figure}[H]
    \centering
    \includegraphics[
        width=0.8\textwidth
    ]{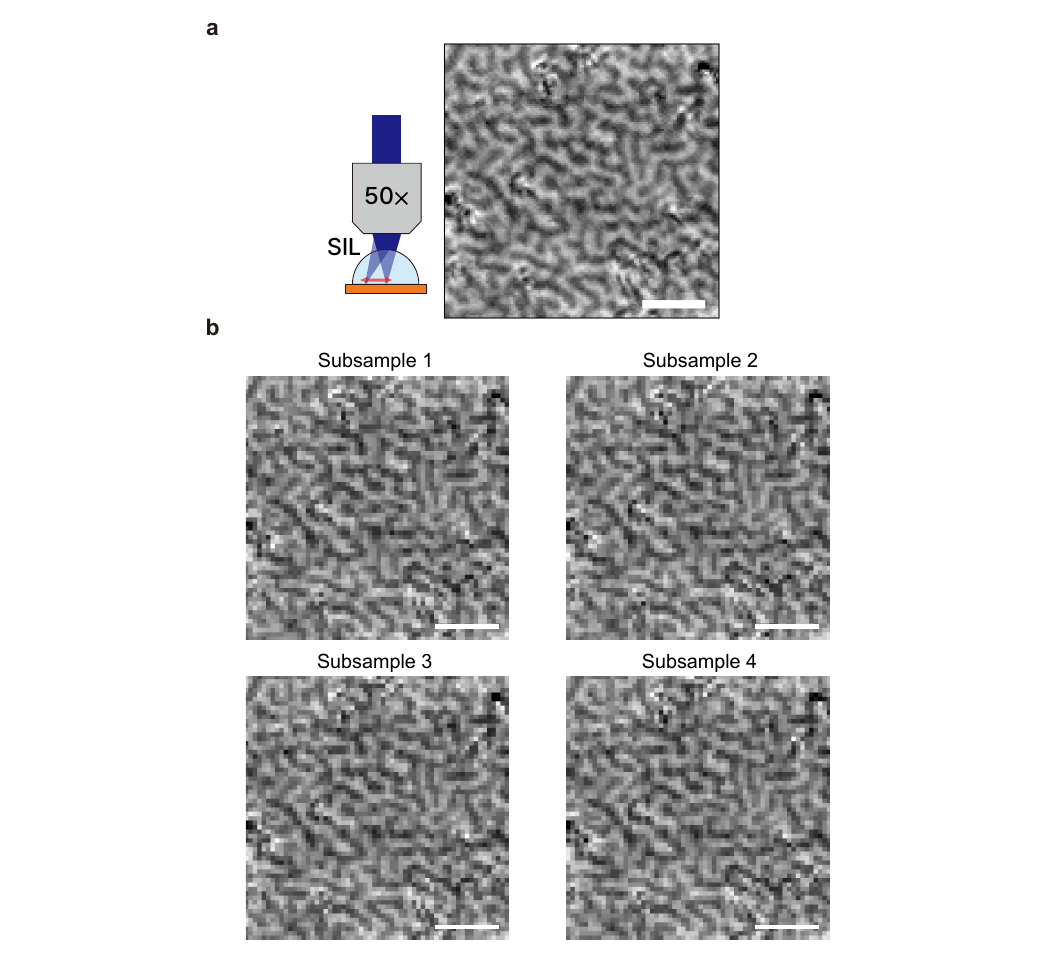}
    \caption{
    Comparison of subsampled SIL-assisted scanning MOKE images with matched sample-plane pixel spacing.
    (a) Original, unsubsampled version of the magnetic-domain image shown in Fig.~3b, acquired using a $50\times$ objective lens with the SIL.
    (b) Four subsampled images (Subsamples 1--4) generated from (a) by subsampling by a factor of two along both spatial axes, using the four possible sampling-grid offsets within each $2\times2$ pixel block.
    The magnetic-domain morphology remains consistent across all four subsampled images, demonstrating that the observed domain structures are robust against variations in the sampling-grid offset.
    All scale bars are $3~\mu\mathrm{m}$.
    }
    \par\smallskip
    {\raggedright\footnotesize\textbf{Alt text:}
    The original SIL-assisted scanning MOKE image acquired using a $50\times$ objective lens and four corresponding subsampled images show consistent magnetic-domain patterns. Fine domain features remain distinguishable across all four sampling configurations despite variations in the sampling-grid offset.
    \par}

\label{fig:sup3}
\end{figure}

To ensure a consistent comparison between conventional and SIL-assisted MOKE imaging, we evaluated the spatial sampling conditions of both configurations. In the laser-scanning measurements, both configurations employed an identical galvanometer voltage step of $3~\mathrm{mV}$, corresponding to an angular step of $3~\mathrm{mdeg}$, the minimum scanning increment available in our experimental setup. The lateral calibration factors were independently determined using a 1951 USAF resolution test target, yielding $61.2~\mu\mathrm{m}~\mathrm{deg}^{-1}$ for conventional imaging and $30.5~\mu\mathrm{m}~\mathrm{deg}^{-1}$ for SIL-assisted imaging. These calibration factors correspond to sample-plane pixel spacings of approximately $184~\mathrm{nm}$ and $92~\mathrm{nm}$, respectively. Consequently, the original SIL-assisted images were sampled approximately twice as densely along each scanning direction as the conventional images.

To eliminate the influence of this sampling-density difference on the comparison of magnetic domain structures, the original SIL-assisted MOKE images were subsampled by a factor of two along both scanning directions. The resulting pixel spacing was approximately $183~\mathrm{nm}$, closely matching the approximate $184~\mathrm{nm}$ spacing of the conventional configuration. Four subsampled images were generated by selecting each of the four possible pixel positions within a $2 \times 2$ sampling block, as shown in Fig.~S3. All four subsampled images exhibit consistent magnetic domain morphology, with the characteristic fine domain structures remaining clearly distinguishable despite the reduced sampling density. This consistency demonstrates that the observed magnetic domain features are robust against variations in the sampling-grid offset and are not solely attributable to the denser spatial sampling of the original SIL-assisted images.

\newpage
\section*{Supplementary Note 6: Quantitative evaluation of spatial resolution in the wide-field configuration}

\begin{figure}[H]
    \centering
    \includegraphics[
        width=0.7\textwidth
    ]{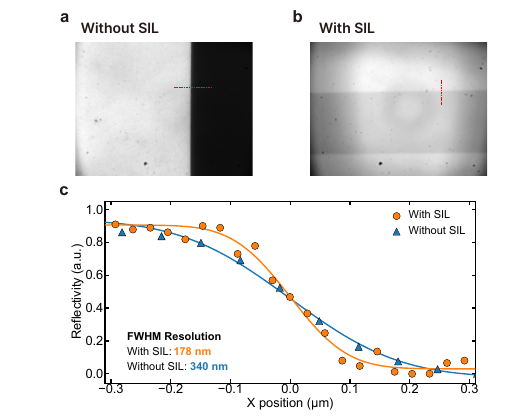}
    \caption{
    Quantitative evaluation of spatial resolution in SIL-assisted wide-field microscopy.
    (a,b) Representative images of a 1951 USAF resolution test target acquired using a $100\times$ objective lens under $405~\mathrm{nm}$ illumination (a) without and (b) with the SIL. The red dashed lines indicate the positions at which intensity profiles were extracted for edge-response analysis.
    (c) Corresponding normalized reflectivity profiles and Gaussian error-function fits obtained from (a) and (b). Orange circles and blue triangles represent the experimental data with and without the SIL, respectively, while the solid lines indicate the corresponding fits. The fitted FWHM values are $340~\mathrm{nm}$ without the SIL and $178~\mathrm{nm}$ with the SIL, corresponding to a spatial resolution enhancement factor of approximately $1.91$.}
    
    \par\smallskip
    {\raggedright\footnotesize\textbf{Alt text:} Wide-field microscopy images of a resolution target and corresponding reflectivity edge profiles compare measurements with and without the SIL. Gaussian error-function fits show a reduction in full width at half maximum from 340 nm without the SIL to 178 nm with the SIL.\par}

    \label{fig:sup5}
\end{figure}

To quantitatively evaluate the spatial resolution enhancement achieved by SIL-assisted wide-field microscopy, we performed additional measurements using a $100\times$ objective lens under $405~\mathrm{nm}$ illumination. Images of a 1951 USAF resolution test target were acquired with and without the SIL to independently characterize the spatial response of the wide-field imaging configuration.

The spatial resolution was evaluated by extracting intensity profiles across the edges of the resolution test target, as indicated by the red dashed lines in Figs.~S4a and S4b. The extracted edge profiles were fitted using Gaussian error functions, and FWHM of the corresponding Gaussian line-spread function was used to characterize the spatial resolution.

The resolution test-target images acquired without and with the SIL are shown in Supplementary Figs.~S4a and b, respectively. The corresponding normalized edge profiles and error-function fits are presented in Fig.~S4c. The fitted FWHM decreased from $340~\mathrm{nm}$ without the SIL to $178~\mathrm{nm}$ with the SIL, corresponding to a spatial resolution enhancement factor of approximately $1.91$.

These results demonstrate that SIL-assisted wide-field microscopy provides a substantial improvement in spatial resolution. The observed reduction in the fitted edge-response width confirms that the resolution enhancement achieved through SIL integration is not limited to the laser-scanning configuration but also extends to camera-based wide-field microscopy.

\newpage
\section*{Supplementary Note 7: Spatial uniformity of SIL-assisted scanning MOKE microscopy}

To evaluate the spatial uniformity of SIL-assisted scanning MOKE microscopy, we performed additional measurements of magnetic domain structures using a $100\times$ objective lens with the SIL. The measurements covered a lateral scanning range from $-50$ to $+15~\mu\mathrm{m}$ and a vertical range from $-7.5$ to $+7.5~\mu\mathrm{m}$, with the optical center of the SIL defined as $x = 0~\mu\mathrm{m}$.

\begin{figure}[H]
    \centering
    \includegraphics[
        width=0.65\textwidth
    ]{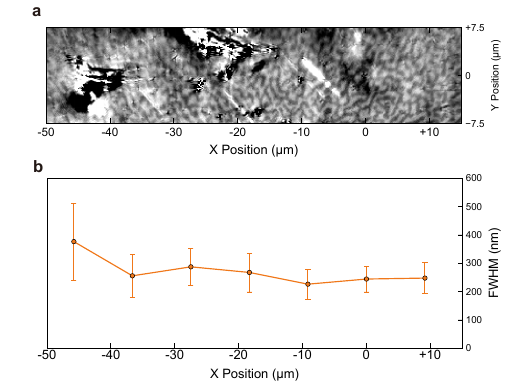}

    \caption{
    Spatial uniformity of SIL-assisted scanning MOKE microscopy.
    (a) Magnetic-domain image acquired using a $100\times$ objective lens with the SIL over a lateral range from $-50$ to $+15~\mu\mathrm{m}$. The optical center of the SIL is defined as $x = 0~\mu\mathrm{m}$ and $y = 0~\mu\mathrm{m}$.
    (b) Spatial variation of the magnetic-domain edge-response width (FWHM) as a function of lateral position. Orange circles represent the mean FWHM values extracted from Gaussian error-function fits, and error bars indicate the standard deviations. The fitted FWHM remains relatively stable up to approximately $-40~\mu\mathrm{m}$ and increases at larger negative lateral offsets, suggesting reduced imaging uniformity beyond this position.
    }
    \par\smallskip
    {\raggedright\footnotesize\textbf{Alt text:} A SIL-assisted scanning MOKE image shows magnetic domains across a lateral scan, alongside a plot of magnetic-domain edge-response width versus distance from the SIL optical center. The measured width remains relatively stable near the center and increases at larger negative lateral offsets.\par}

    \label{fig:sup6}
\end{figure}

The spatial uniformity was quantitatively evaluated by extracting intensity profiles across magnetic domain boundaries at different lateral positions. The extracted profiles were fitted using Gaussian error functions, and the FWHM of the corresponding Gaussian line-spread function was used to characterize the magnetic-domain edge-response width. The magnetic-domain image is shown in Fig.~S5a, while the mean FWHM values and their standard deviations at different lateral positions are presented in Supplementary Fig.~S5b.

The fitted FWHM remained relatively stable, typically around $200$--$300~\mathrm{nm}$, within approximately $35$--$40~\mu\mathrm{m}$ of the optical center along the investigated negative $x$ direction. At larger lateral offsets, the measured FWHM increased and became more variable, indicating a degradation in the magnetic-domain edge response toward the outer region of the field of view.

This spatial variation may be associated with off-axis optical aberrations introduced by the SIL and/or alignment-related effects. These results provide an experimental assessment of the spatial uniformity and practical usable imaging range of the SIL-assisted scanning MOKE configuration.

\newpage

\section*{Supplementary Note 8: Quantitative analysis of magnetic-domain edge responses at cryogenic temperature
}

To quantitatively evaluate the performance of SIL-assisted MOKE microscopy under cryogenic conditions, we performed additional wide-field MOKE measurements at 210 K using a $50\times$ objective lens, both with and without the SIL.

\begin{figure}[H]
    \centering
    \includegraphics[
        width=0.7\textwidth
    ]{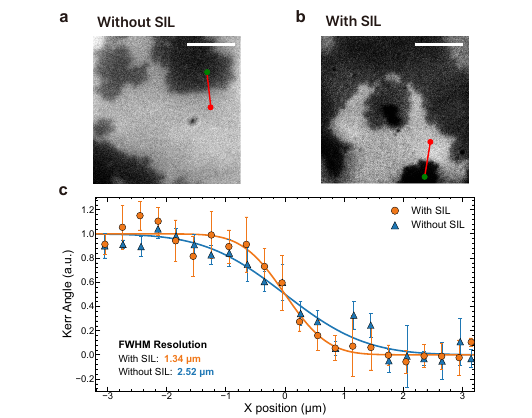}

    \caption{
    Quantitative comparison of cryogenic wide-field MOKE edge responses with and without the SIL at 210 K.
    (a,b) Representative magnetic-domain images acquired (a) without and (b) with the SIL using a $50\times$ objective lens at 210 K. The red lines indicate the positions at which intensity profiles were extracted for edge-response analysis. The scale bars correspond to $10~\mu\mathrm{m}$.
    (c) Corresponding normalized MOKE intensity profiles and error-function fits. Orange circles and blue triangles represent the experimental data with and without the SIL, respectively, while the solid curves indicate the corresponding fits. The Gaussian FWHM values extracted from the fits are $1.34~\mathrm{\mu m}$ with the SIL and $2.52~\mathrm{\mu m}$ without the SIL, corresponding to an approximately $1.9$-fold enhancement in the magnetic-domain edge-response width under cryogenic conditions.
    }
    \par\smallskip
    {\raggedright\footnotesize\textbf{Alt text:} Cryogenic wide-field MOKE images and magnetic-domain edge profiles compare imaging at 210 K with and without the SIL. Gaussian error-function fits yield edge-response widths of 1.34 $\mu$m with the SIL and 2.52 $\mu$m without it, indicating approximately 1.9-fold sharper measured edge responses.\par}

    \label{fig:sup7}
\end{figure}

Representative magnetic-domain images acquired without and with the SIL are shown in Figs.~S6a and S6b, respectively. To characterize the spatial response of the MOKE imaging system, intensity profiles were extracted across magnetic-domain boundaries along the red lines indicated in the images. The extracted profiles were normalized and fitted using Gaussian error functions, and the FWHM of the corresponding Gaussian line-spread function was used to characterize the magnetic-domain edge-response width.

The normalized MOKE intensity profiles and corresponding error-function fits are presented in Supplementary Fig.~S6c. The fitted FWHM decreased from $2.52 \pm 0.70~\mu\mathrm{m}$ without the SIL to $1.34 \pm 0.37~\mu\mathrm{m}$ with the SIL, corresponding to an approximately $1.9$-fold enhancement in the magnetic-domain edge-response width at 210 K.

The measured edge-response widths are larger than the theoretical diffraction-limited estimates. This discrepancy may be partly associated with additional optical aberrations introduced by the cryogenic measurement system, including possible spherical aberration arising from the cryostat optical window. 

Nevertheless, the observed reduction in the magnetic-domain edge-response width provides quantitative evidence of improved magnetic-domain imaging performance with the SIL under cryogenic conditions. These results support the applicability of SIL-assisted wide-field MOKE microscopy at 210 K, although the extracted edge-response widths do not independently establish the optical spatial resolution of the cryogenic imaging system.

\newpage
\section*{Supplementary Note 9: Comparison of cryogenic wide-field MOKE imaging with and without the SIL at 210 K}

To evaluate the effect of the SIL on magnetic-domain imaging under cryogenic conditions, additional wide-field MOKE measurements were performed at 210~K. Magnetic-domain images were acquired both with and without the SIL using the same $50\times$ objective lens.

Figure S7 presents representative magnetic-domain images acquired at applied magnetic fields of 0, 100, and 120~mT. Before each measurement, the sample was demagnetized by applying a magnetic field of alternating polarity, starting from an amplitude of 100 mT (20 mT above the sample’s saturation field) with decreasing amplitude in steps of 5 mT. The same demagnetization procedure was applied for both measurements to ensure consistent magnetic history.

The magnetic-domain configurations evolve with increasing magnetic field in both configurations, eventually approaching magnetic saturation at 120~mT. Notably, magnetic domains with similar morphologies to those presented in Fig.~6 of the main text are also observed without the SIL, showing an increase in domain width at 210~K.

\begin{figure}[htbp]
    \centering
    \includegraphics[width=0.65\linewidth]{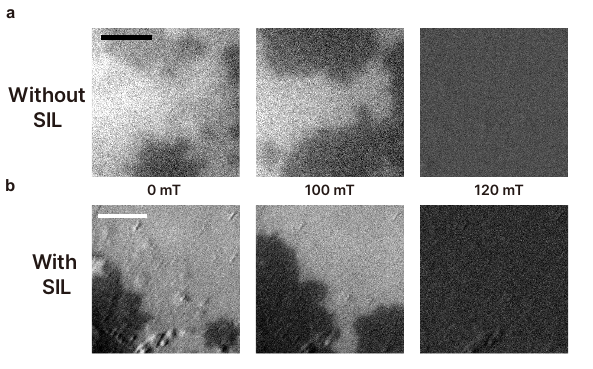}
    \caption{
    Comparison of magnetic-domain evolution with and without the SIL at 210 K.
    Representative wide-field MOKE images acquired
    \textbf{(a)} without and \textbf{(b)} with the SIL
    using the $50\times$ objective lens at 210~K
    under applied magnetic fields of 0, 100, and 120~mT.
    All scale bars are 10~$\mu$m.
    }
    \par\smallskip
    {\raggedright\footnotesize\textbf{Alt text:} Wide-field MOKE images acquired at 210 K compare magnetic-domain evolution under increasing applied magnetic fields with and without the SIL. In both configurations, the magnetic domains evolve from a multidomain state toward magnetic saturation as the field increases.\par}

    \label{fig:sup8}
\end{figure}

\newpage
\section*{Supplementary Note 10: Angle-dependent magneto-optic scattering and air-gap dependence}

To investigate the dependence of the MOKE signal on air-gap thickness, we performed anisotropic transfer-matrix-method (TMM) calculations for air gaps of \(0\), \(10\), \(20\), \(50\), and \(100~\mathrm{nm}\). The magnetic multilayer was modeled as
\[
[\mathrm{Pt}(5~\mathrm{nm})/\mathrm{Co}(0.9~\mathrm{nm})/
\mathrm{MgO}(1.5~\mathrm{nm})]_{15}.
\]
At a wavelength of \(405~\mathrm{nm}\), the complex refractive indices were set to
\[
n_{\mathrm{Pt}}=1.74+2.88i,\qquad
n_{\mathrm{Co}}=1.59+2.99i,\qquad
n_{\mathrm{MgO}}=1.76.
\]
The Pt refractive index was obtained by converting the dielectric function reported by Raki\'c \textit{et al.},\cite{Rakic1998} while the Co refractive index was determined by linear interpolation between the neighboring wavelengths reported by Johnson and Christy.\cite{JohnsonChristy1974} The MgO refractive index was calculated from the dispersion relation reported by Stephens and Malitson.\cite{StephensMalitson1952} The magneto-optical coupling parameter of Co was set to
\[
g=0.020+0.015i.
\]

The magneto-optical response of the Co layers was described by a dielectric tensor with antisymmetric off-diagonal components,
\[
\boldsymbol{\epsilon}_{\mathrm{Co}}
=
\begin{pmatrix}
\epsilon_{\mathrm{Co}} & ig & 0\\
-ig & \epsilon_{\mathrm{Co}} & 0\\
0 & 0 & \epsilon_{\mathrm{Co}}
\end{pmatrix},
\]
where \(\epsilon_{\mathrm{Co}}\) is the diagonal dielectric constant. The sign of \(g\) reverses when the magnetization is reversed. Pt, MgO, and air were treated as isotropic media.

Using the \(4\times4\) Berreman formalism,\cite{Berreman1972} we calculated the propagation of the tangential electromagnetic-field components through each layer. For a layer \(j\) of thickness \(d_j\), the propagation matrix is
\[
\mathbf{M}_j
=
\exp\!\left[
i k_0 d_j\,\boldsymbol{\Delta}_j(q)
\right],
\qquad
k_0=\frac{2\pi}{\lambda},
\]
where \(\boldsymbol{\Delta}_j\) is the Berreman propagation matrix determined by the dielectric tensor of the layer and the normalized in-plane wavevector
\[
q\equiv\frac{k_{\parallel}}{k_0}
=\mathrm{NA}_{\mathrm{conv}}
=n_{\mathrm{SIL}}\sin\theta_{\mathrm{SIL}}.
\]

Here, \(\theta_{\mathrm{SIL}}\) is the incidence angle of an individual plane-wave component inside the SIL. The total transfer matrix was constructed by multiplying the layer matrices in the order of optical propagation from the SIL toward the substrate. Applying the electromagnetic boundary conditions at the incident and substrate interfaces yielded the reflection Jones matrix. This formalism accounts for multiple internal reflections, interference, and magneto-optical polarization conversion throughout the multilayer.
\begin{figure}[htbp]
    \centering
    \includegraphics[width=1\linewidth]{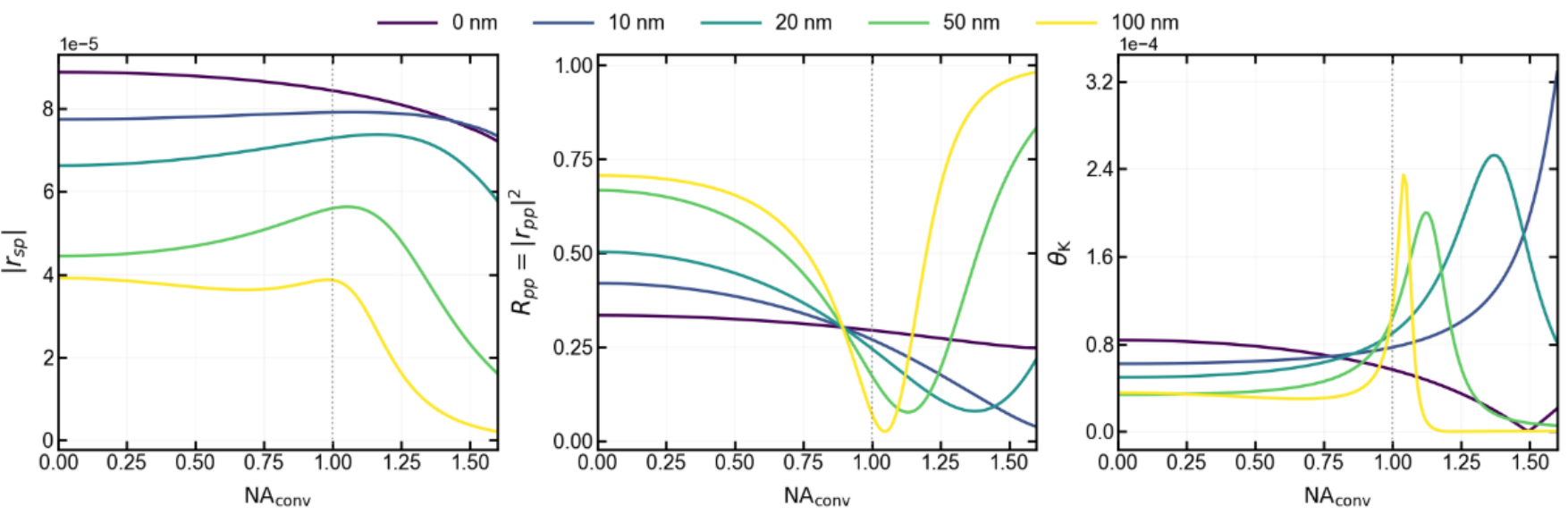}
    \caption{
    Anisotropic transfer matrix method (TMM) calculations for the  [Pt (5 nm)/Co (0.9 nm)/MgO (1.5 nm)]$_{15}$ multilayer. The cross-polarized reflection amplitude, co-polarized reflectance, and Kerr rotation are shown as functions of \(\mathrm{NA}_{\mathrm{conv}}\) for air-gap thicknesses of 0, 10, 20, 50, and 100 nm. The vertical dashed lines indicate \(\mathrm{NA}_{\mathrm{conv}}=1\).
    }
    \par\smallskip
    {\raggedright\footnotesize\textbf{Alt text:} Three-panel anisotropic TMM calculations for a platinum/cobalt/magnesium oxide multilayer. The panels show the cross-polarized amplitude, co-polarized reflectance and Kerr rotation versus effective numerical aperture. Curves correspond to air gaps of 0, 10, 20, 50, and 100 nm; a vertical dashed line marks an convoluted numerical aperture of 1.\par}

    \label{fig:sup9}
\end{figure}

For \(p\)-polarized incident light, the co-polarized reflection coefficient \(r_{pp}\) describes reflection into the \(p\)-polarized channel, whereas the cross-polarized reflection coefficient \(r_{sp}\) describes magneto-optical polarization conversion into the \(s\)-polarized channel. In the presence of an air gap, plane-wave components with \(\mathrm{NA}_{\mathrm{conv}}>1\) are evanescent within the gap. Increasing the air-gap thickness generally weakens their coupling to the magnetic multilayer.

As shown in Fig.~S8, the co-polarized reflectance, $R_{pp}=\lvert r_{pp}\rvert^2,$ exhibits a nonmonotonic dependence on the air-gap thickness in the high-\(\mathrm{NA}_{\mathrm{conv}}\) regime. At \(\mathrm{NA}_{\mathrm{conv}}=1.6\), the reflectance initially decreases, reaching its lowest value among the five gap thicknesses considered at \(10~\mathrm{nm}\). It subsequently increases toward unity as reflection at the SIL--air interface becomes dominant. In contrast, the cross-polarized reflection amplitude \(\lvert r_{sp}\rvert\) is substantially suppressed at larger air-gap thicknesses. At \(\mathrm{NA}_{\mathrm{conv}}=1.6\), it retains approximately \(80\%\) and \(20\%\) of its zero-gap value at air gaps of \(20\) and \(50~\mathrm{nm}\), respectively, and approximately \(3\%\) at \(100~\mathrm{nm}\).

Although the absolute cross-polarized amplitude \(\lvert r_{sp}\rvert\) decreases as the air gap increases, the Kerr rotation can initially increase. The Kerr rotation is defined as
\[
\theta_{K} = \operatorname{Re}\!\left(\frac{r_{sp}}{r_{pp}}\right).
\]
At \(\mathrm{NA}_{\mathrm{conv}}=1.6\), this ratio is higher for a \(10~\mathrm{nm}\) gap than for zero gap because \(\lvert r_{pp}\rvert\) is suppressed more strongly over this range. The nonmonotonic behavior results from differences in the interference of multiple reflections in the two polarization channels; it does not indicate an enhancement of the magneto-optical scattering itself.

\begin{figure}[htbp]
    \centering
    \includegraphics[width=0.5\linewidth]{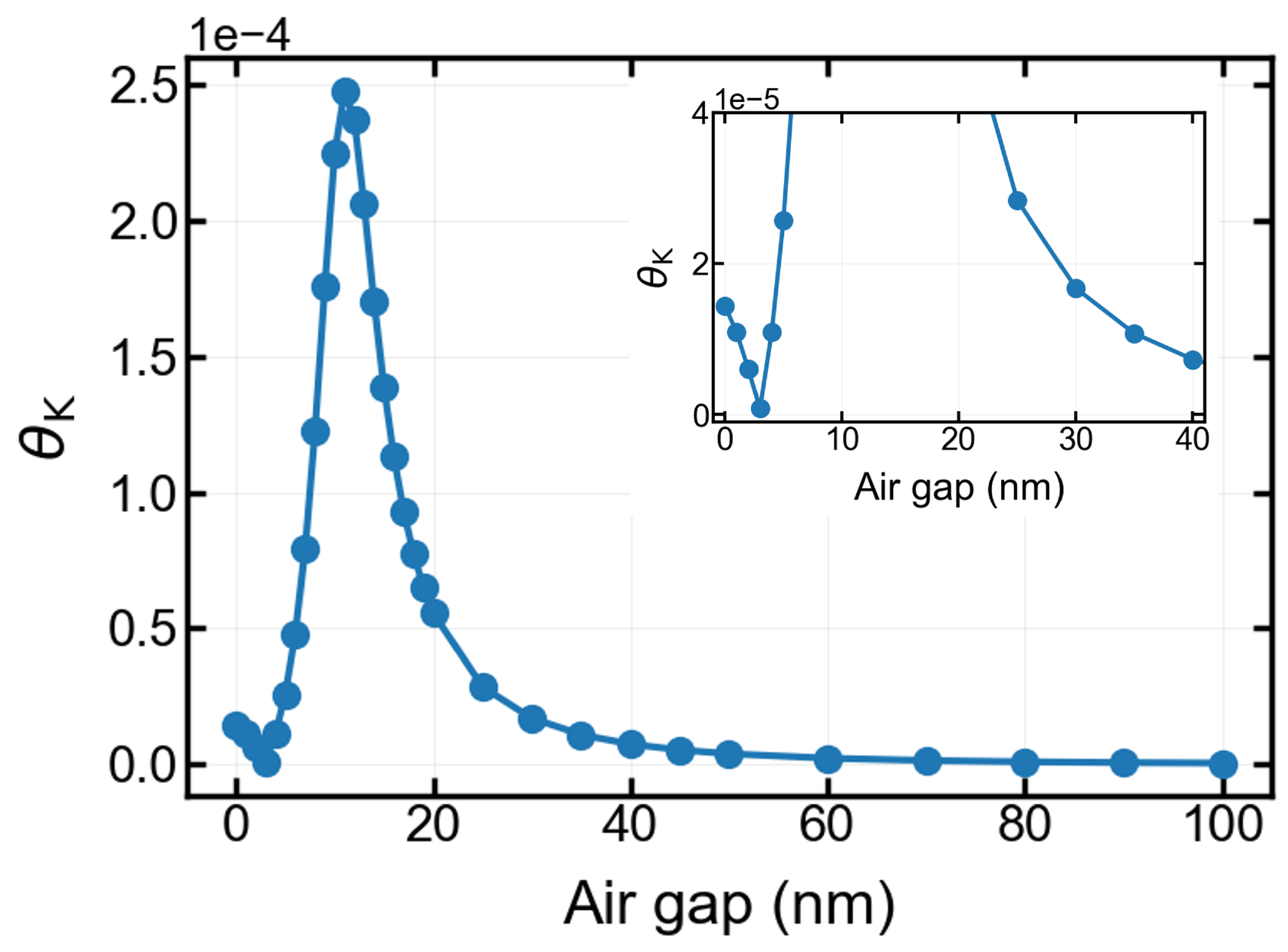}
    \caption[Air-gap dependence of the Kerr rotation at convoluted NA 1.6]{%
    Air-gap dependence of the Kerr rotation at 
    \(\mathrm{NA}_{\mathrm{conv}}=1.6\)
    . The inset shows an enlarged view of the air-gap range from 0 to 40~nm, highlighting the comparable Kerr rotation magnitudes at air-gap thicknesses of 0 and approximately 30~nm.
}
    \par\smallskip
    {\raggedright\footnotesize\textbf{Alt text:} Plot of the Kerr rotation versus air-gap thickness at an effective numerical aperture of 1.6. The signal varies nonmonotonically, and the inset enlarges the 0–40 nm range, showing comparable signal magnitudes at 0 and approximately 30 nm.\par}

    \label{fig:sup10}
\end{figure}

To further assess the air-gap dependence of the Kerr rotation, we calculated this ratio at \(\mathrm{NA}_{\mathrm{conv}}=1.6\). As shown in Fig.~S9, its magnitude varies nonmonotonically and reaches a maximum at approximately \(11~\mathrm{nm}\). For air gaps up to approximately \(30~\mathrm{nm}\), the Kerr rotation remains comparable to its zero-gap value and can exceed it at intermediate gap thicknesses. Thus, the Kerr rotation does not necessarily decrease in proportion to the absolute cross-polarized reflection amplitude.

In the present configuration, the actual air gap may vary depending on the surface flatness and contact conditions between the SIL and the sample. More precise and reproducible control of the air gap could be achieved in future implementations using an active gap-control system, as previously demonstrated in SIL-based near-field optical recording.\cite{Zijp2005}

% ============================================================
% Supplementary References
% ============================================================
\clearpage
\bibliography{supp_refs}